\documentclass[apj,twocolumn,twocolappendix,floatfix]{openjournal}

\DeclareRobustCommand{\VAN}[3]{#2}
\let\VANthebibliography\thebibliography
\def\thebibliography{\DeclareRobustCommand{\VAN}[3]{##3}\VANthebibliography}

\makeatletter
\def\frontmatter@title@below{\vspace*{0.1in}}
\def\frontmatter@above@affilgroup{\vspace*{0.1in}}
\def\frontmatter@above@affiliation{\vspace*{0pt}}
\makeatother

\usepackage{xcolor}
\usepackage{textgreek}
\usepackage[utf8]{inputenc}
\usepackage[english]{babel}

\usepackage[nolist]{acronym}

\newcommand{\ergcm}[1]{erg~cm$^{-2}$ s$^{-1}$}

\usepackage{hyperref}
\hypersetup{
    unicode, 
    colorlinks=true,
    linkcolor=linkcolor,
    citecolor=linkcolor,
    filecolor=linkcolor,
    urlcolor=linkcolor,
}
\usepackage{color,colortbl}
\definecolor{linkcolor}{rgb}{0.0,0.3,0.5}
\usepackage{tensind}
\tensordelimiter{?}
\DeclareGraphicsExtensions{.bmp,.png,.jpg,.pdf}
\usepackage{verbatim}
\usepackage[normalem]{ulem}
\usepackage{orcidlink}
\usepackage{soul}

\graphicspath{ {./figs/} }
\makeatletter
\def\@eapj@cap@font{\normalfont}
\makeatother

\begin{document}
\title{Photometric and Orbital stability analysis of two red nova progenitors and one extreme low-mass-ratio contact binary.}

\author{Surjit S. Wadhwa\textsuperscript{1}\orcidlink{0000-0002-7011-7541}}
\email{S.Wadhwa3@westernsydney.edu.au}
\author{Miroslav D. Filipovi\'c \textsuperscript{1}\orcidlink{0000-0002-4990-9288}}
\author{Nicholas F. H.  Tothill \textsuperscript{1}\orcidlink{0000-0002-9931-5162}}
\author{Ain Y. De Horta \textsuperscript{1}\orcidlink{0000-0001-9677-1499}}
\author{Bojan Arbutina \textsuperscript{2}\orcidlink{0000-0002-8036-4132}}

\affiliation{1. School of Science, Western Sydney University, Locked Bag 1797, Penrith NSW 2751, Australia}

\affiliation{2. Department of Astronomy, Faculty of Mathematics, University of Belgrade, Studentski trg 16, 11000 Belgrade, Serbia.\\}

\begin{abstract}
    Although contact binary systems are common, only one merger event has been confirmed. Recent theoretical updates suggest that orbital stability is quite robust, and potential merger candidates are correspondingly rare. We report the photometric analysis and orbital stability review of three  Solar-mass contact binary systems. Two fall into the instability profile based on the revised criteria, while another is near the instability range. CI Coronae Borealis (CI CrB) has an estimated mass of the primary component of 1.08$M_{\sun}$, Solar metallicity, and a mass ratio ($q$) of 0.078 and an instability mass ratio range of 0.077--0.093. ASAS J004430--0231.2 (A0044), with an estimated primary component mass of 0.95$M_{\sun}$, demonstrates significant and highly variable O'Connell effect. Analysis of ground based and TESS observations indicates a mass ratio of 0.098 with instability range of 0.010--0.107. The estimated mass of the primary component of CRTS J002655.3--061820 (C0026) is not as well constrained as the other two examples: Secondary calibration estimates range from 0.91$M_{\sun}$ to 1.22$M_{\sun}$. Our analysis indicates a mass ratio of 0.077 which indicates a stable configuration at the adopted metallicity. However, at the instability mass ratio (0.048--0.058) the secondary would be below the hydrogen fusion mass limit.
    \end{abstract}


\section{Introduction}

Low-mass contact binary systems (LMCBs) are a class of close binary stars in which two components share a common outer envelope and have both evolved to fill or overfill their respective Roche lobes. Typically, these systems have short orbital periods (generally less than one day) and exhibit mass transfer and energy exchange between the components \citep{1968ApJ...153..877L}. Of particular interest are systems with extreme mass ratios, conventionally defined as those with a secondary-to-primary mass ratio (\(q=M_2/M_1\)) below approximately 0.25. These binaries provide important laboratories for investigating stellar structure, mass transfer, angular momentum evolution and the long-term stability of close binary systems \citep{2008MNRAS.390.1577G}. Their importance extends beyond binary stellar evolution, as contact binaries are potential progenitors of stellar mergers that may produce luminous red novae, rapidly rotating single stars, and other unusual stellar remnants. The merger of V1309 Scorpii, which was observed to undergo a dramatic outburst in 2008, provides compelling observational evidence for this evolutionary pathway and has stimulated considerable interest in identifying other systems approaching coalescence \citep{2011A&A...528A.114T}.

Recent research has focused on understanding the orbital stability of contact binaries, particularly those with extreme mass ratios. The classical Darwin instability criterion predicts that a synchronised binary becomes dynamically unstable when its total spin angular momentum exceeds approximately one-third of its orbital angular momentum \citep{1980A&A....92..167H}. This criterion in the case of contact binaries can be connected to some critical mass-ratio for stability. More recent theoretical developments have refined the critical mass-ratio criterion by incorporating the internal structure of the stellar components, particularly their gyration radii, which describe the distribution of stellar mass and consequently their moments of inertia \citep{2021MNRAS.501..229W}. More recent work has demonstrated that stellar age and metallicity independently influence the critical mass ratio for instability, with older and more metal-poor systems generally exhibiting greater orbital stability \citep{2024MNRAS.535.2494W}. These findings highlight the limitations of identifying potential merger candidates solely through extremely low mass ratios relying on critical values for ZAMS Solar metallicity stars. Furthermore, recent photometric and spectroscopic investigations of low-mass-ratio contact binaries have demonstrated the importance of accurately determining system geometry, component masses and stellar activity when assessing orbital stability.

Identifying potential contact binary merger progenitors from large-scale survey photometry requires particular attention to systems exhibiting extreme mass ratios, which are considered important indicators of possible merger evolution. Time-series photometry from surveys such as TESS \citep{2023ApJS..268....4F}, All Sky Automated Survey - Supernovae (ASAS-SN) \citep{2018MNRAS.477.3145J}, Catalina \citep{2014ApJS..213....9D} and Zwicky Transient Facility (ZTF) \citep{2020ApJS..249...18C} provides an opportunity to identify short-period overcontact eclipsing binaries through their characteristic continuous light curves and eclipse morphology. We use the techniques described in \citet{2022arXiv220800626W} to identify three potential red nova progenitors for follow-up observations and orbital stability analysis.

\section{Observations} 

\subsection{CI Coronae Borealis}
CI Coronae Borealis (CI CrB) was first identified as a $\delta$ Scuti-type variable by the Robotic Optical Transient Search Experiment~I (ROTSE-I) in 2000 \citep{2000AJ....119.1901A, 2004AJ....128.1847J}. Using an automated neural network framework, \citet{2024ApJS..273...31W} reported a mass ratio of 0.07 based on Catalina survey photometry. We observed CI~CrB from June~5, 2024, to August~7, 2026 with the Las Cumbres Observatory suite of 0.4-m telescopes. Images were acquired in the Bassell~V and B bands and differential photometry was performed using the Astroimage~J software package \citep{2017AJ....153...77C}. 2MASS 16081186+2814548 was the comparison star \citep[V = 13.27, B = 14.12,][]{2015AAS...22533616H} and 2MASS 16081746+2806003 was the check star. Exposure times were 40 seconds for V band and 50 seconds for B band. Apparent magnitudes at various phases of the light curve are summarised in Table~1.

\subsection{ASAS J004430--0231.2}
ASAS J004430--0231.2 (A0044) was first classified as a variable and contact binary by the All Sky Automated Survey \citep{2002AcA....52..397P}. Automated analysis of the Catalina survey photometry by \citet{2020ApJS..247...50S} reported a mass ratio of 0.09. We first observed the system in September 2025 with the Las Cumbres Observatory suite of 0.4-m telescopes. Unfortunately, technical issues limited us to an incomplete V-band curve. This demonstrated a large O'Connell effect, with the secondary maxima about 0.08 magnitude fainter than the primary maxima. The September 2025 light curve acquired by the TESS mission also demonstrated a significant O'Connell effect. We observed the system again on October~7,~2026, in V and B bands with exposure times of 35~seconds and 45~seconds, respectively. No significant O'Connell effect is observed in either band, with maximum variations of 0.03~magnitude in both bands. The system was observed by the TESS mission multiple times from 2020 to 2025. Our LCO V band (2025 and 2026) and TESS light curves from 2020 to 2025 clearly demonstrate a variable O'Connell effect ranging from minimal variation in 2023 (TESS) and 2026 (current study) to significant variation in maxima in 2020 (TESS) and 2025 (TESS and our observations). 
In addition, the 2021 TESS light curves show reversal of the O'Connell effect, with the secondary maximum brighter. The LCO V and TESS light curves of A0044 from 2020 to 2026 are illustrated in Figure 1. As with CI~CrB we used the AstroImage~J package to perform differential photometry on our current observations with 2MASS 0045016-0232335 as the comparison star (V = 12.71, B = 13.39) and 2MASS 00445031-0238573 as the check star. Magnitudes at various phases of the light curve are summarised in Table~1.

\begin{figure}
    \centering
    \includegraphics[width=0.79\linewidth]{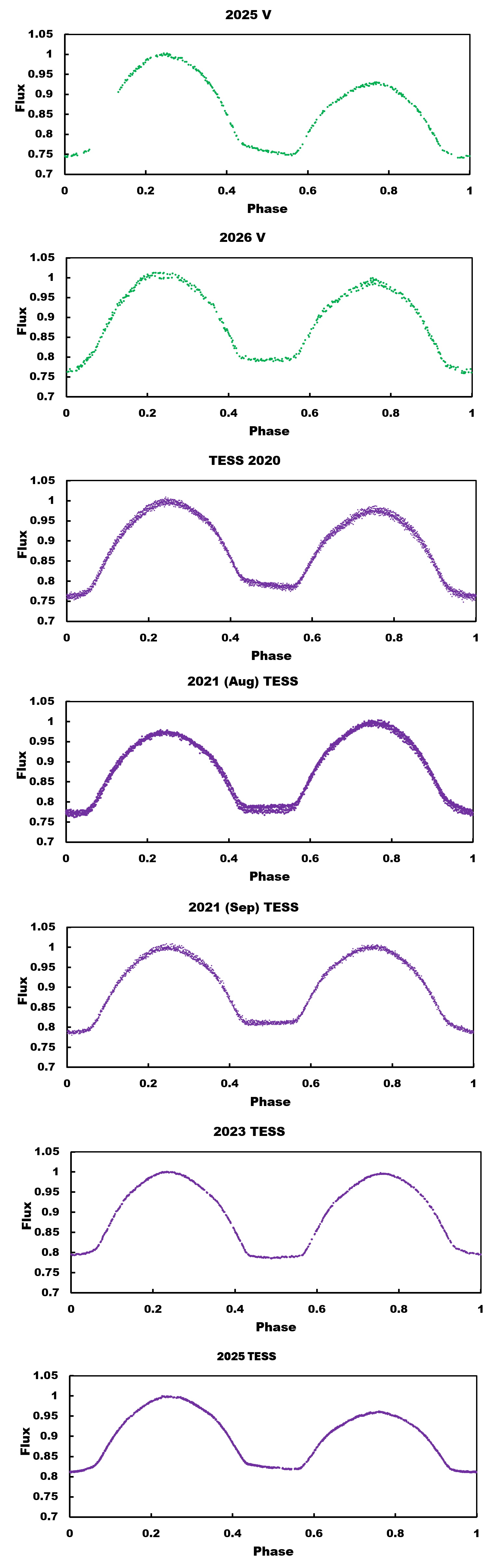}
    \caption{The V band (Green) and TESS (Purple) light curves for V0044 from 2020 to 2026. There is clear variability in the O'Connell effect with minimal variations in maxima in 2026 and 2023 and marked variation in 2025 (both V and TESS observations). In addition, there is a suggestion of reversal of the O'Connell effect in August 2020 with the first (phase 0.25) maxima fainter than the second (phase 0.75) maxima. The brightess (flux) has been normalised to the maximum brightness.}
    \label{fig:placeholder}
\end{figure}


\subsection{CRTS J002655.3--061820}
CRTS J002655.3--061820 (C0026) was reported as a variable and a contact binary by the Catalina survey \citep{2014ApJS..213....9D}. Automated analysis of survey photometry by \citet{2024ApJS..273...31W} reported a mass ratio of 0.10. We observed C0026 over 2 nights, October~15 and 16, 2026, with the Las Cumbres Observatory suite of 0.4-m telescopes. Images were acquired in V and B bands with exposure times of 40 and 50 seconds, respectively. Differential photometry was again performed using the AstroImage~J package with 2MASS 0027175-0623448 (V = 13.57, B = 14.34) as the comparison star and 2MASS 00272088-0614126 as the check star. Magnitudes at various phases of the light curve are summarised in Table~1.

\begin{table*}
    \centering
    \setlength\extrarowheight{5pt}
    \begin{tabular}{|c|c|c|c|}
    \hline
        ~ & \textbf{CI CrB} & \textbf{A0044} & \textbf{A0026} \\ \hline
        \textbf{Phase 0.25} & 13.146 (V), 13.575 (B) & 13.116 (V), 13.840 (B) & 13.584 (V), 14.160 (B) \\ \hline
        \textbf{Phase 0.5} & 13.341 (V), 13.758 (B) & 13.385 (V), 14.110 (B) & 13.817 (V), 14.390(B) \\ \hline
        \textbf{Phase 0.75} & 13.143 (V), 13.555 (B) & 13.146 (V), 13.866 (B) & 13.588 (V), 14.176 (B) \\ \hline
        \textbf{Phase 1.0} & 13.374 (V),  13.837 (B) & 13.430 (V), 14.178 (B) & 13.834 (V), 14.400 (B) \\ \hline
        \textbf{Amplitude} & 0.228 (V), 0.282 (B) & 0.314 (V), 0.338 (B) & 0.250 (V),  0.240 (B) \\ \hline
        \textbf{Amplitude TESS} & 0.23 & 0.32 & 0.25 \\ \hline
    \end{tabular}
    \caption{Apparent V and B band magnitudes at various phases along with V, B and TESS amplitudes. }
    \label{tab:placeholder}
\end{table*}

\section{Period Analysis} 
 Analysis of Variance (ANOVA) provides a useful statistical approach for determining the orbital periods of eclipsing binary stars, particularly when working with survey photometry characterised by poor or irregular temporal cadence. Unlike conventional observed - computed (O-C) techniques that rely heavily on the accurate sampling of high-cadence phased light curves acquired over long periods, the ANOVA method evaluates the periodicity of a signal by examining the variance of photometric observations within phase bins for a range of trial periods. A statistically significant reduction in the variance indicates that observations folded at a particular trial period exhibit a coherent phase-dependent pattern, allowing potential orbital periods to be identified even when the photometric sampling is sparse or unevenly distributed \citep{1996ApJ...460L.107S}. The technique was used by \citet{2011A&A...528A.114T} to show the exponential period decay of the V1309 Sco red nova progenitor from Optical Gravitational Lensing Experiment (OGLE) survey photometry. \citet{2023PASP..135i4201W, 2026OJAp....957764W} used similar methods to show no change in period for a number of extreme low mass ratio contact binaries.

 We use the ANOVA technique to examine the periodicity of survey photometry for all three systems. We use the available photometric data from ASAS, ASAS-SN, Catalina and ZTF surveys. We sampled multiple bands, where available, from the ZTF survey data, as these were acquired at different times, increasing the overall temporal coverage. All three systems were observed by the TESS mission. Although TESS photometry is of high cadence with many potential times of minima recorded, all observations are made over a very short period of time ($\approx$ 20 days). Even when the system is observed over several years, the overall temporal cadence is still quite small, with a maximum of 7 years for A0044 in our study. For this reason, we have treated each set of TESS observations as a single observation block and included each block as a separate survey observation.

 We find that there are no significant changes in the periods of all three systems. The period variations are illustrated in Figure 2. We refine the ephemerides of the systems using times of minima from our observations and the mean of the survey periods ($\pm$) standard error of measurement (SEM) as follows:\\\\
 CI CrB:\\$HJD_{min} = 2460466.97944 (\pm420) + 0.3500435 (\pm100) \times E$\\\\
 A0044:\\$HJD_{min} = 2461320.18485 (\pm427) + 0.2838068 (\pm103)  \times E$\\\\
 C0026:\\$HJD_{min} = 2461329.34536 (\pm286) + 0.2947149 (\pm300)  \times E$\\


\begin{figure}
    \centering
    \includegraphics[width=1\linewidth]{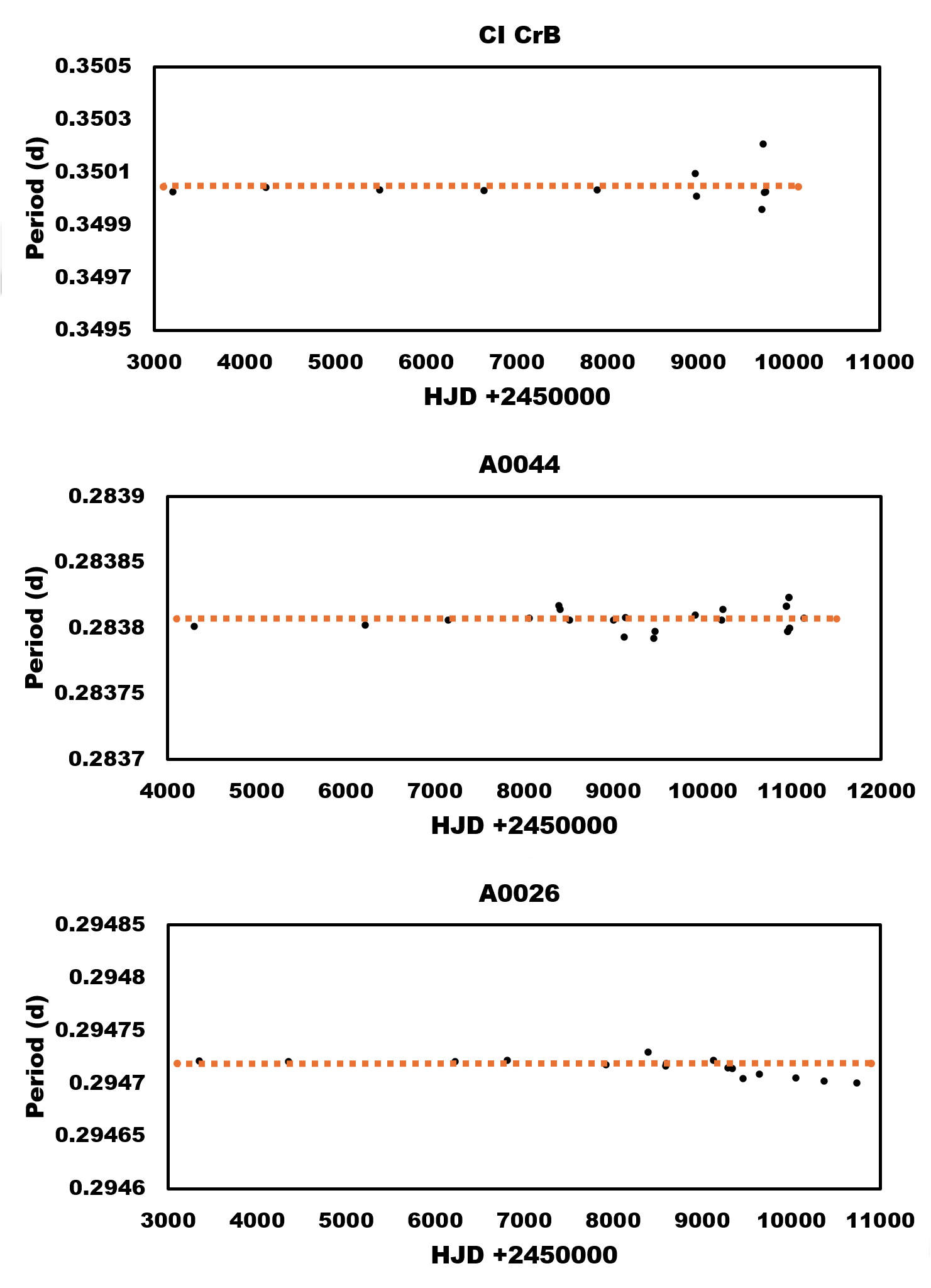}
    \caption{Period analysis of all three systems based on various survey photometry data spanning up to 21 years. No significant change in period is demonstrated for all systems. The dashed orange line represents the average period.}
    \label{fig:placeholder}
\end{figure}

 
\section{Light Curve Analysis}
Light curves for all three systems demonstrate complete secondary eclipses. 
For totally eclipsing systems, the geometric constraints provided by the eclipses allow the photometric mass ratio to be determined with considerably greater precision than for partially eclipsing contact binaries. Photometric analysis of each contact binary system was performed using the Wilson–Devinney (WD) code, employing a systematic mass-ratio search ($q$-search) procedure. The observed light curves were phased using the orbital period and modeled assuming an overcontact configuration (Mode 3). An initial estimate of the primary component's temperature was adopted (and fixed) from its observed colour or spectral classification. To determine the photometric mass ratio, a grid of trial mass ratios, over a wide range, was investigated, with the mass ratio held fixed at each grid point while the remaining adjustable parameters, including the orbital inclination ($i$), surface potential ($\Omega$), temperature of the secondary component ($T_2$) and the scaling luminosity parameter ($L_1$), were optimised using the WD differential-correction (DC) algorithm. The DC iterations were continued until convergence was achieved for each trial mass ratio, and the corresponding sum of squared residuals was recorded. The resulting residual distribution was then examined to identify the mass ratio associated with its global minimum, which was adopted as the best-fitting initial photometric mass ratio. A subsequent refinement of the grid around the minimum provided a more precise estimate of the mass ratio and the associated geometric parameters \citep{2021MNRAS.501..229W}. In all cases, the gravity-darkening ($g_1 = g_2 = 0.32$) and bolometric albedo ($A_1 = A_2 = 0.5$) coefficients were fixed at their theoretically appropriate values for convective envelopes, while the limb-darkening coefficients were adopted from \citet{1993AJ....106.2096V}. 

We selected TESS photometry with the least amount of scatter along with our V and B band observations to obtain a simultaneous light curve solution. Simultaneous modelling of photometric light curves obtained at different wavelengths is important because it provides stronger constraints on the system parameters than fitting individual passbands independently. By requiring a common set of geometrical parameters, including the mass ratio, orbital inclination, and surface potentials, the simultaneous solution ensures a consistent physical description of the binary system across all observed wavelengths. Furthermore, combining multiple passbands increases the overall photometric constraints and reduces parameter degeneracies, potentially improving the reliability and precision of the derived system parameters \citep{1994PASP..106..921W}. With respect to CI CrB, we analysed our 2026 data along with the 2023 TESS data, which show no significant O'Connell effect, thus avoiding the need for a spotted solution. As noted by \citet{2024RAA....24h5018W} and references therein, there is significant correlation between geometric light curve parameters and star spot parameters such that potentially many solutions with differing geometric parameters can arise, providing equally good fits between observed and modelled light curves.   

Convergence of simultaneous solutions was successful for A0044 and A0026. The observed and fitted light curves are illustrated in Figure 4. The simultaneous solution did not converge for CI CrB. From Table~1 we note that the V and TESS amplitudes for CI CrB are 0.23 magnitude while the B amplitude is 0.28 magnitude. The primary eclipse is deeper in the blue band, suggesting that the secondary is not as bright at shorter wavelengths. Fitting the B band light curve separately yields the same mass ratio, as the simultaneous V and TESS band solution, except the secondary is cooler by over 200K. In an extreme mass-ratio contact binary, energy transfer through the common envelope may not produce perfectly uniform surface temperatures with cooler or warmer regions at different wavelengths \citep{2009MNRAS.396.2176J}. We used the simultaneous solution for V and TESS bands and fitted the B band to this solution. As can be seen in Figure 3, the B band solution demonstrates a poorer fit. The geometric parameters derived from the light curve modelling are summarised in Table~2.

\begin{figure}
    \centering
    \includegraphics[width=1\linewidth]{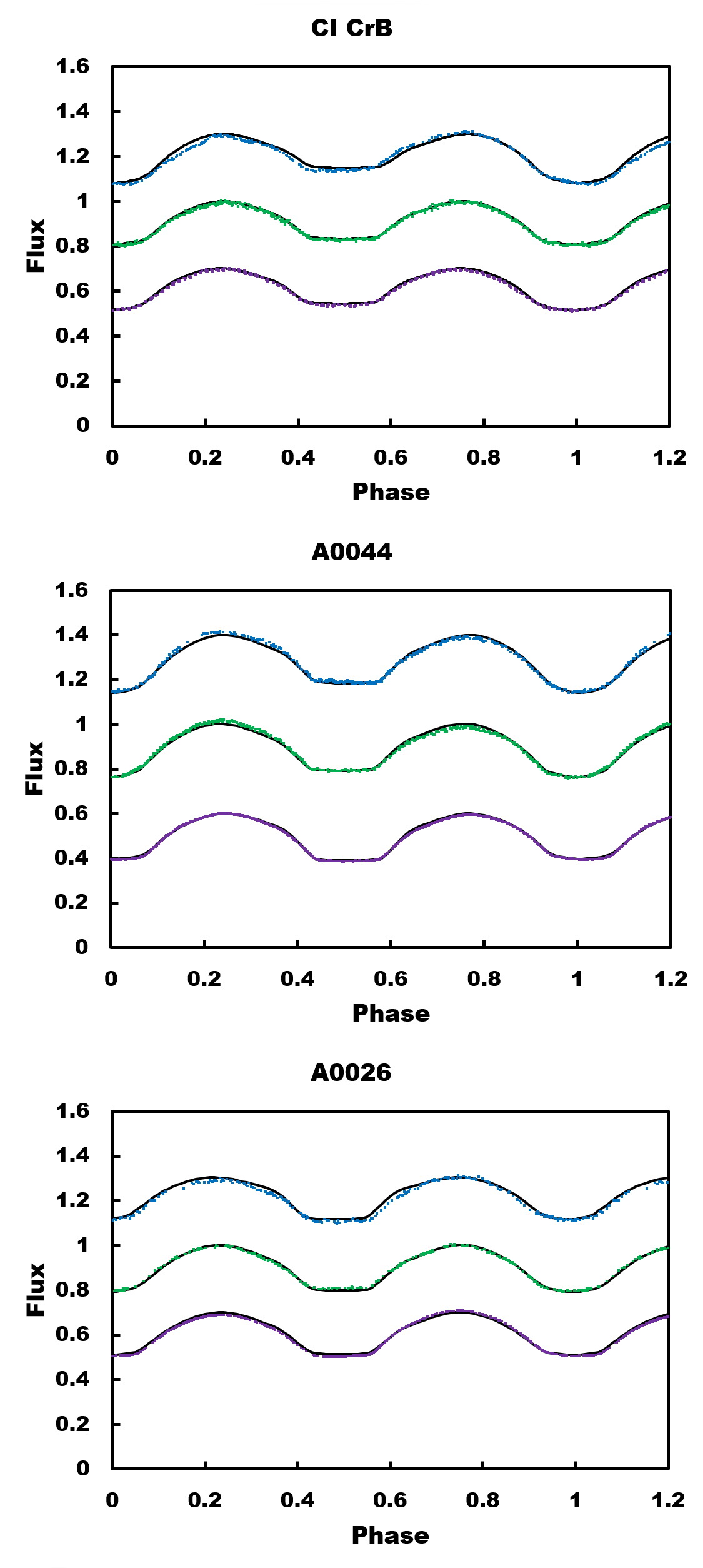}
    \caption{WD modeling for all three systems. The black line indicates the WD model with green (V), blue (B) and purple (TESS) observations. All light curves were normalised to the maximum brightness. The B and TESS curves were shifted vertically for clarity. }
    \label{fig:placeholder}
\end{figure}


We reviewed the contribution of third light at various solutions near the estimated minimum mass ratio; however, we found no appreciable contribution in all three systems. When considering the possibility of a tertiary component, the Gaia Renormalised Unit Weight Error (RUWE) provides a useful diagnostic \citep{2018A&A...616A...2L}. In general, a RUWE value exceeding 1.4 indicates that the observed astrometric motion is poorly described by a single-star model, potentially suggesting the presence of an unresolved stellar companion. For our three systems, the RUWE values are 1.29 (CI CrB), 1.08 (A0044) and 1.57 (A0026). The extremely low mass ratio noted for A0026 may be an underestimate; even though we find no clear evidence for a third light, the GAIA astrometric motion indicator suggests a possible close companion.

\begin{table*}[!ht]
    \centering
    \setlength\extrarowheight{5pt}
    \begin{tabular}{|c|c|c|c|}
    \hline
        ~ & \hfil \textbf{CI CrB} & \hfil \textbf{A0024} & \hfil \textbf{A0026} \\ \hline
        \hfil $\mathit{T_1}$$\mathrm{(K)}$ - Fixed & \hfil 6060 & \hfil 5774 & \hfil 6040 \\ \hline
        \hfil \textbf{$\mathit{ T_2}$ $\mathrm{(K)}$} & 5816 $\pm 20$ & 5764 $\pm 28$ & 6264 $\pm 20$ \\ \hline
        \hfil Mass Ratio ($\mathit{q}$) & 0.078 $\pm 0.002$ & 0.098 $\pm 0.001$ & 0.077 $\pm 0.001$ \\ \hline
        \hfil Incl.(${^o}$) & 90 $^{+0.00}_{-0.4}$ & 85.6 $\pm 1.7$ & 76.8 $\pm 0.4$ \\ \hline
        \hfil Fillout (\%) & 54 $\pm 6$ & 43 $\pm 5$ & 67 $\pm 8$ \\ \hline
        \hfil {$\mathit{r_1}$} & 0.6144 & 0.5958 & 0.6185 \\ \hline
        \hfil {$\mathit{r_2}$} & 0.2088 & 0.2195 & 0.2134 \\ \hline
        \hfil {$\mathit{M_1/M_{\sun}}$} & 1.08 $\pm 0.04$ & 0.95 $\pm 0.03$ & 1.07 $\pm 0.07$ \\ \hline
        \hfil {$\mathit{M_2/M_{\sun}}$} & 0.084 $\pm 0.002$ & 0.093 $\pm 0.002$ & 0.082 $\pm 0.003$ \\ \hline
        \textbf{$a$ ($\mathit{R_{\sun}}$)} & 2.23$\pm0.03$ & 1.83$\pm0.03$& 1.97$\pm0.04$ \\ \hline
        \textbf{\hfil $\mathit{R_1/R_{\sun}}$} & 1.36$\pm0.02$ & 1.09$\pm0.02$ & 1.17$\pm0.03$ \\ \hline
       \textbf{\hfil $\mathit{R_2/R_{\sun}}$} & 0.46$\pm0.02$ & 0.40$\pm0.02$ & 0.43$\pm0.03$ \\ \hline
    \end{tabular}
    \caption{Geometric and Absolute parameters for all three systems. SMA is the orbital separation (a).}
    \label{tab:placeholder}
\end{table*}

\section{Absolute Parameters and Orbital Stability}
\subsection{Absolute Parameters}
The absolute parameters of a binary system can be determined by combining the photometric solutions with the orbital period and Kepler's third law. The critical parameter is the estimated mass of the primary component. Many authors adopt various mass-period relations to estimate the mass of the primary. These have been regularly updated; see \citet{2022MNRAS.510.5315P} and references therein. Unfortunately, these have large uncertainties, we have chosen to adopt the mean $\pm$ standard error of measurement (SEM) of various indirect estimates, including one derived from our direct observations. Unfortunately, these have large uncertainties. We have therefore chosen to adopt the mean $\pm$ standard error of measurement (SEM) of various indirect estimates, including one derived from our direct observations. Where available, we used the estimated mass from the GAIA DR3, StarHorse 2 database \citep{2022yCat.1354....0A}, the $J-H$ colour \citep{2003yCat.2246....0C} and updated calibration tables from \citet{2013ApJS..208....9P} and an estimate based on the updated mass-period relation from \citet{2022MNRAS.510.5315P}. In addition, we estimated the mass of the primary from our observations. As the secondary eclipse is complete, the apparent magnitude at phase 0.5 represents light from the primary component. We estimate the absolute magnitude of the primary component based on GAIA distance and the distance-corrected extinction as described in \citet{2023PASP..135g4202W}. The mass of the primary component is then estimated from the updated calibration tables from \citet{2013ApJS..208....9P}. The estimated mass of the primary components is summarised in Table~2.

Other absolute parameters such as the mass of the secondary component follow from the mass ratio, the separation from Kepler's third law, the mean fractional radii (\(r_1\) and \(r_2\)) obtained from the WD solution are converted into absolute radii using the orbital separation ($a$), such that \(R_1=r_1a\) and \(R_2=r_2a\) \citep{2005JKAS...38...43A}. The absolute parameters are summarised in Table~2.\\

\subsection{Orbital Stability}
Recent advances in the study of low-mass-ratio contact binary systems have renewed interest in their long-term orbital stability and potential evolutionary connection to stellar mergers. Large-scale photometric surveys, particularly TESS and ground-based time-domain surveys, have facilitated the identification of an increasing population of systems with extremely low mass ratios, providing important observational constraints on the final stages of contact binary evolution. Theoretical investigations have refined the classical Darwin instability criterion, which predicts orbital instability when the total spin angular momentum approaches one-third of the orbital angular momentum, and consequent critical mass ratio. Recent work has demonstrated that the critical mass ratio for instability is not universal but depends on several factors, including the mass of the primary component, internal density distribution (gyration radius), metallicity, age and degree of overcontact \citep{2024MNRAS.535.2494W, 2024SerAJ.208....1A}.

\citet{2024MNRAS.535.2494W} provide a comprehensive update on the orbital instability mass ratio of low-mass contact binaries, incorporating the effects of metallicity and, to some extent, the age of contact binary systems. We use the equations from \citet{2024MNRAS.535.2494W} to determine the instability mass ratio range (from marginal to full overcontact) for each of our systems. An estimate of the system metallicity is required to determine the instability mass ratio range. In the case of CI CrB we use the spectroscopic metallicity of $[\mathrm{Fe/H}] = 0.097$ from the Large Sky Area Multi-Object Fibre Spectroscopic Telescope (LAMOST) database \citep{2012RAA....12..723Z}. For A0044 and A0026, no spectroscopic metallicity is available, and we use the corrected GAIA metallicity as described in \citet{2024MNRAS.527....1W}. The metallicity adopted for A0044 was $[\mathrm{Fe/H}] = -0.023$, and for A0026, $[\mathrm{Fe/H}] = -1.13$. 

The instability mass ratio ranges from marginal contact to full overcontact for each system are as follows:\\
\noindent\\
CI CrB: 0.077 -- 0.093 (modelled mass ratio = 0.078)
A0024:  0.100 -- 0.107 (modelled mass ratio = 0.098)
A0026:  0.048 -- 0.058 (modelled mass ratio = 0.077)\\

The modelled mass ratios for CI CrB and A0024 are within or below the instability limits. In the case of A0026, the modelled mass ratio would fall in the stable range; however, the estimated mass of the secondary component at the instability mass ratios would range from $0.052M_{\sun} - 0.062M_{\sun}$, 
well below the theoretical limit for main sequence hydrogen fusion \citep{2023A&A...671A.119C}. It is likely that the system will remain stable, with a merger potentially occurring only once the system is unable to maintain a classical contact binary-like configuration.

\section{Summary and Conclusion}
The orbital stability analysis reveals contrasting evolutionary characteristics among these three extreme low-mass-ratio contact binary systems. 

Based on the age and metallicity-dependent instability criteria of \citet{2024MNRAS.535.2494W}, the modelled mass ratios of both CI CrB and A0024 lie at or below their respective predicted instability thresholds. Their extremely low mass ratios therefore suggest that these systems may be approaching the final stages of orbital evolution, making them potential candidates for future stellar merger events and associated red nova transients. 

In contrast, A0026, with similar mass primary component to CI CrB and A0024, has a modelled mass ratio comfortably above its predicted instability range, suggesting that it is not currently subject to the same degree of Darwin instability. However, the secondary component mass inferred at the predicted instability threshold would fall significantly below the theoretical minimum mass required for sustained hydrogen fusion. This raises the possibility that A0026 represents a low-mass, low-metallicity contact binary system with merger potentially occurring through an alternative evolutionary pathway as the system becomes unable to sustain its contact configuration. It is possible that the merger may occur in a manner similar to a large planetary merger through slow accretion over several months prior to the final plunge. Such mergers are also thought to result in red nova like transients, although of much lesser intensity. \citep{2023MNRAS.524L..94S}

Collectively, these systems underline the importance of considering age, metallicity and stellar structure when evaluating the orbital stability of extreme low-mass-ratio contact binaries. In particular, the results suggest that systems with similar mass primaries and similar mass ratios do not necessarily imply identical evolutionary outcomes. While CI CrB and A0024 represent potential candidates for merger-driven evolution, A0026 may provide an important observational example of a stable long-term evolution of an extremely low-mass-ratio contact binary in a low-metallicity environment.\\

\section*{Acknowledgments}

\noindent This work makes use of observations from the Las Cumbres Observatory global telescope network.\\\\
\noindent This work has made use of data from the European Space Agency (ESA) mission
{\it Gaia} (\url{https://www.cosmos.esa.int/gaia}), processed by the {\it Gaia}
Data Processing and Analysis Consortium (DPAC,
\url{https://www.cosmos.esa.int/web/gaia/dpac/consortium}). Funding for the DPAC
has been provided by national institutions, in particular the institutions
participating in the {\it Gaia} Multilateral Agreement.\\
{

BA acknowledges the funding provided by the Science Fund of the Republic of Serbia through project \#7337 "Modeling Binary Systems That End in Stellar Mergers and Give Rise to Gravitational Waves" (MOBY), and by the Ministry of Science, Technological Development and Innovation of the Republic of Serbia through the contract \# 451-03-33/2026-03/200104.
}
\\
\newpage

\bibliographystyle{apalike}

\bibliography{oja_template}




\end{document}